\documentclass[11pt]{article}

\usepackage[preprint]{acl}

\usepackage{times}
\usepackage{latexsym}
\usepackage[T1]{fontenc}
\usepackage[utf8]{inputenc}
\usepackage{microtype}
\usepackage{inconsolata}

\usepackage{amsmath}
\usepackage{amssymb}
\usepackage{amsthm}
\usepackage{booktabs}
\usepackage{graphicx}
\usepackage{multirow}
\usepackage{array}
\usepackage{tabularx}
\usepackage{enumitem}
\usepackage{algorithm}
\usepackage{algorithmic}

\newcommand{\pbench}{\texorpdfstring{P\textsuperscript{4}Bench}{P4Bench}}
\newtheorem{lemma}{Lemma}

\title{\pbench{}: Proof-Carrying, Publicly Verifiable, and Privacy-Preserving LLM Evaluation via Zero-Knowledge Proofs}

\author{%
  Enhan Zhao$^{1,2}$ \quad Yuanrui Zhang$^{1}$ \quad Zhang Zhang$^{1}$ \quad
  Wei Wu$^{2,*}$ \quad Di He$^{1,*}$\\[5pt]
  \normalfont\normalsize $^{1}$Peking University \qquad $^{2}$Ant International, Ant Group\\[3pt]
  \normalfont\small $^{*}$Correspondence:
  \href{mailto:wuwei19850318@gmail.com}{\texttt{wuwei19850318@gmail.com}},
  \href{mailto:di_he@pku.edu.cn}{\texttt{di\_he@pku.edu.cn}}%
}

\hypersetup{
  pdftitle={P4Bench: Proof-Carrying, Publicly Verifiable, and Privacy-Preserving LLM Evaluation via Zero-Knowledge Proofs},
  pdfauthor={Enhan Zhao, Yuanrui Zhang, Zhang Zhang, Wei Wu, Di He}
}

\begin{document}
\maketitle

\begin{abstract}
Public mathematical benchmarks often release reusable solutions that risk data contamination, whereas private benchmarks require trusting a central judge with both answers and scores, creating a dilemma between public auditability and answer protection. To handle this, we introduce \textbf{\pbench{}}, a \textbf{p}roof-carrying, \textbf{p}ublicly verifiable, and \textbf{p}rivacy-\textbf{p}reserving framework that separates checking a construction from publishing it. Each task releases a statement, arithmetic verifier circuit, and scoring rule; solvers publish signed Groth16 proofs (optionally certifying graded bounds) for public auditing, while the harness enforces decoding policies. Across 86 Circom verifier circuits (51 solvable, 35 open-frontier) and seven models, 128k solvable accuracy spans 2.0\%--84.3\% (0/35 open), while post-hoc rescoring up to 256k on fixed outputs reverses the top two (46/51 vs.\ 43/51, under Neon's wider native window). Verification is lightweight: each signed submission is 1,086\,B (723\,B bare proof) and verifies in 0.25\,s, with all 141 model proofs audited in 10.1\,s. We release these signed proofs and 86 witness-free encoders for independent reproduction.
\end{abstract}

\section{Introduction}
\label{sec:intro}

Mathematical benchmarks for large language models (LLMs) have moved from grade-school and competition datasets~\citep{cobbe2021training,hendrycks2021measuring,he2024olympiadbench,gao2025omni,yue2024harp,sun2026challenging} to research-level problems~\citep{glazer2024frontiermath,wang2026horizonmath,ravi2026formalproofbench}. At this frontier, evaluation runs into a tension between \emph{public auditability} and \emph{answer protection}. Open benchmarks publish both problems and reference solutions, allowing anyone to reproduce scores at the price of rapid test-set leakage into training data~\citep{li2024open,golchin2024time,wang2025fragility,wu2026reasoning}, while post-hoc contamination detectors remain unreliable~\citep{shi2024detecting,zhang2024pretraining,zhang2025min,fu2025does,zhang2026unfamiliar}.

Recent frontier benchmarks respond by keeping test sets private behind central harnesses~\citep{glazer2024frontiermath,rajore2024truce,ravi2026formalproofbench}. That prevents scraping, but external researchers can no longer inspect problems, check grading code, or recompute scores, and model providers must still send raw answers to a central judge. When a model (even an unreleased internal model) finds a nontrivial mathematical object, such as an improved combinatorial graph, a compact tensor decomposition, or a rational sum-of-squares (SOS) certificate, disclosing that witness both creates a training target and gives away the construction itself.

To handle this dilemma, we separate \emph{checking a construction} from \emph{disclosing it} in \textbf{\pbench{}}, a \textbf{p}roof-carrying, \textbf{p}ublicly verifiable, and \textbf{p}rivacy-\textbf{p}reserving evaluation framework built on zero-knowledge proofs (ZKPs)~\citep{goldreich1986prove,groth2016size}. The maintainer publishes problem statements, deterministic arithmetic verifier circuits, and a signed round manifest with scoring rules, without an answer key. A solver generates a succinct Groth16 proof that a private construction satisfies the circuit, and a registered participant signs the submission. For example, a prover can certify a matrix multiplication scheme with at most 28 products, or a minimax switching matrix with imbalance at most 47, without revealing its entries.

This design draws a clean line between cryptographic proof and harness policy: whether a construction satisfies a mathematical predicate is checkable independently of how it was found, whereas tool isolation, attempt selection, and output budgets are enforced by the evaluation harness. \pbench{} makes mathematical credit publicly auditable while pairing the proofs with a submission ledger so readers can replay different scoring cutoffs on fixed outputs. Our contributions are threefold:

\paragraph{(1) Auditable ZKP protocol.}
We formalize \pbench{} for feasibility, primal--dual global optimality, and graded bound relations, combining key-bound Groth16 proofs with Ed25519-signed envelopes and a signed round manifest (Section~\ref{sec:method}).

\paragraph{(2) 86-problem audited math benchmark.}
We compile 86 deterministic Circom circuits across Mathematics~(32), Theoretical Computer Science~(38), and Economics \& Computation~(16), spanning 51 verified-solvable problems and 35 open-frontier targets audited via a circuit walkthrough, boundary tests, bounded enumeration, and failure reviews (Section~\ref{sec:benchmark}).

\paragraph{(3) Frontier evaluation and public artifact.}
Evaluating seven models yields 2.0\%--84.3\% solvable accuracy at 128k (90.2\% at 256k; 0/35 on open targets), backed by a witness-free package releasing all 141 signed proofs and a metered ledger for replaying eight scoring cutoffs (Section~\ref{sec:experiments}).

\section{Related Work}
\label{sec:related}

\subsection{Mathematical Benchmarks and Contamination Mitigation}

Empirical audits confirm that benchmark contamination significantly inflates LLM scores on established mathematical competitions relative to newly released problems~\citep{balunovic2025matharena,liang2026much,wu2026reasoning}. Prior mitigation approaches fall into three families:

\paragraph{Private~benchmarks.} TRUCE~\citep{rajore2024truce}, FrontierMath~\citep{glazer2024frontiermath}, and FormalProofBench~\citep{ravi2026formalproofbench} withhold test sets behind central harnesses. While blocking direct crawling, secrecy eliminates public verification of problems and grading and still exposes answers to a central judge.

\paragraph{Live~benchmarks.} MathArena~\citep{balunovic2025matharena}, LiveCodeBench~\citep{jain2025livecodebench}, and LiveBench~\citep{white2025livebench} continually ingest fresh items. Protection decays once solutions circulate and requires perpetual curation while complicating longitudinal comparisons.

\paragraph{Perturbed~benchmarks.} Methods such as GSM-Symbolic~\citep{mirzadeh2025gsm} and DynaMath~\citep{zou2025dynamath} randomize surface numbers or templates, while CapBencher~\citep{ishida2025can} randomizes answer labels to cap Bayes accuracy; yet solution structures stay correlated or labels remain exposed upon checking.

Table~\ref{tab:comparison} summarizes these trade-offs: by keeping problems and circuits public while withholding accepted witnesses, \pbench{} prevents routine answer-key disclosure without losing public verifiability or requiring continual curation.

\begin{table*}[t]
  \centering
  \small
  \setlength{\tabcolsep}{9pt}
  \begin{tabular}{lccccc}
    \toprule
    \textbf{Evaluation Paradigm} & \shortstack{\textbf{Public} \\ \textbf{Problems}} & \shortstack{\textbf{Contamination} \\ \textbf{Resistance}} & \shortstack{\textbf{Public} \\ \textbf{Verifiability}} & \shortstack{\textbf{Low Ongoing} \\ \textbf{Curation}} & \shortstack{\textbf{Answer} \\ \textbf{Privacy}} \\
    \midrule
    Standard public benchmark & \checkmark & $\times$ & \checkmark & \checkmark & $\times$ \\
    Private benchmark & $\times$ & \checkmark & $\times$ & $\times$ & $\triangle$ \\
    Live benchmark & \checkmark & $\triangle$ & \checkmark & $\times$ & $\times$ \\
    Perturbed benchmark & \checkmark & $\triangle$ & \checkmark & \checkmark & $\times$ \\
    \textbf{\pbench{} (ours)} & \checkmark & $\triangle$ & \checkmark & \checkmark & \checkmark \\
    \bottomrule
  \end{tabular}
  \caption{Typical trade-offs across benchmark paradigms. $\triangle$ denotes intermediate guarantees: private benchmarks expose answers to a central judge; live and perturbed benchmarks provide time-limited or surface-level contamination resistance; \pbench{} keeps problems public while hiding accepted witnesses beyond the statement and any disclosed bound.}
  \label{tab:comparison}
\end{table*}

\subsection{Zero-Knowledge Proofs for LLMs and Formal Reasoning}
\label{subsec:zkp_llm}

Recent ZKP systems for LLMs verify \emph{model inference} rather than \emph{answer validity}: zkLLM~\citep{sun2024zkllm} and NANOZK~\citep{wang2026nanozk} prove that a declared model produced an output while still revealing it. Conversely, \pbench{} proves that a private witness satisfies a public mathematical relation without disclosing it, making the two directions orthogonal and composable. For formal theorem proving, zkPi~\citep{laufer2024zkpi} proves Lean~\citep{de2015lean} derivations in zero knowledge (57.9\% of the standard library, 14.1\% of mathlib within 4.5\,min/theorem). \pbench{} targets the complementary regime of explicit constructions, algebraic certificates, and quantitative optimization, compiling deterministic checkers into compact Groth16 circuits that prove in seconds and verify in fractions of a second.

\section{The \pbench{} Framework}
\label{sec:method}

\begin{figure*}[t]
  \centering
  \includegraphics[width=0.90\textwidth]{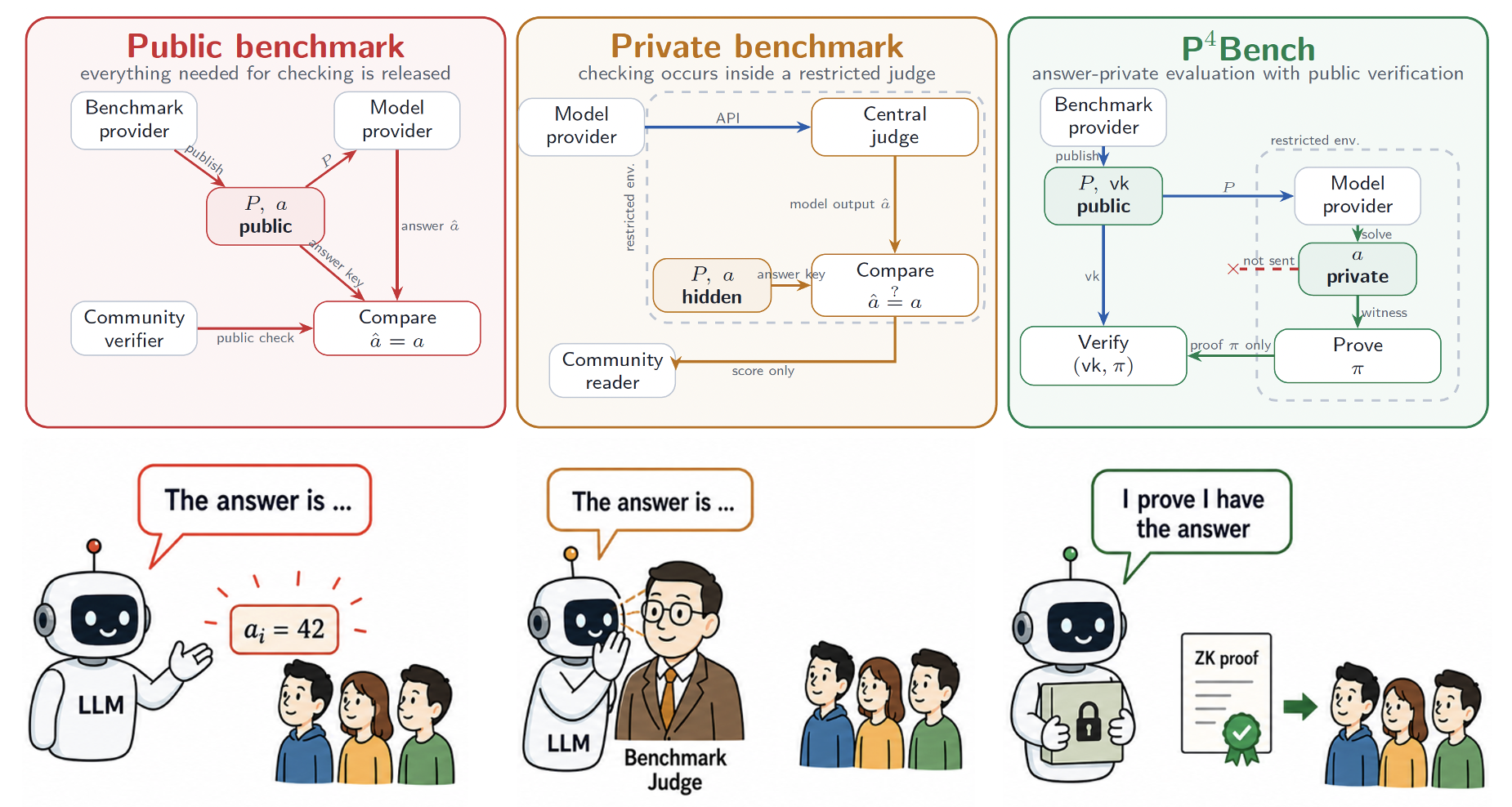}
  \caption{Comparison of benchmark data flows. Public benchmarks release answer keys; private benchmarks hide problems while exposing raw answers to a central judge; \pbench{} keeps answers and witnesses inside the solver's environment and publishes only succinct, key-bound signed Groth16 submissions plus certified objective bounds for graded tasks.}
  \label{fig:workflow}
\end{figure*}

\subsection{Roles and Certification Relations}
\label{subsec:public_relation}

We distinguish three roles: a \emph{solver} constructs an answer and generates a proof; a registered \emph{participant} $\mathcal{P}$ signs a submission for credit; and an \emph{auditor} $\mathcal{V}$ verifies published submissions (solver and participant coincide in self-hosted runs, though the protocol does not require it). Separately, an evaluation \emph{harness} applies execution policies such as tool isolation and output-token cutoffs when selecting eligible model responses.

Let $\mathbb{F}_p$ be the BN254 scalar field of prime order $p > 2^{253}$. For each task $i \in [n] := \{1,\dots,n\}$, the maintainer publishes a statement $P_i$, a deterministic verification predicate $R_i(P_i, s_i, w_i) \in \{0,1\}$ over a public scalar $s_i \in \mathbb{F}_p$ and private witness $w_i$ (encoding construction $a_i$ and auxiliary certificates such as dual multipliers, Gram factors, or cleared denominators), and a pass rule $\tau_i \subseteq \mathbb{F}_p$ (writing $s_i \models \tau_i$ for $s_i \in \tau_i$). Because \emph{feasibility} differs from \emph{global optimality}, \pbench{} uses two interfaces spanning three semantics:
\begin{enumerate}[label=(\arabic*),leftmargin=*,itemsep=1pt,topsep=1.5pt]
    \item \textbf{Exact / Feasibility.} Non-threshold tasks fix $s_i = 1$ with $\tau_i = \{1\}$, certifying (a) \emph{structural feasibility} (e.g., an exact Nash equilibrium) or (b) \emph{global optimality}, when $w_i$ pairs a primal solution with a dual or SOS certificate of zero duality gap. Threshold-feasibility tasks expose a certified bound $s_i \models \tau_i$ (e.g., \texttt{P81}'s $s_i \le 47$).
    \item \textbf{Graded Optimization.} Certifies that $w_i$ is feasible and achieves a \emph{public objective bound} $s_i \in \mathbb{F}_p$ (upper for minimization, lower for maximization, or active-slot count) satisfying $\tau_i$, enabling quantitative comparison among accepted submissions.
\end{enumerate}
Any satisfying construction passes, avoiding brittle canonical-string matching while keeping certification semantics explicit.

\subsection{Signed Submissions and Public Audit}
\label{subsec:p4bench_protocol}

Each predicate $R_i$ compiles once into an arithmetic circuit with public inputs $x_i = (s_i,\rho_{i,\mathcal{P}}) \in \mathbb{F}_p^2$ (Circom \texttt{public [target, rho]}, with $P_i$ fixed in $\mathsf{vk}_i$), yielding shared Groth16 keys $(\mathsf{ek}_i, \mathsf{vk}_i)$. For each round, maintainer $\mathcal{B}$ holds an Ed25519 keypair $(\mathsf{sk}_{\mathcal{B}}, \mathsf{pk}_{\mathcal{B}})$ and publishes a signed manifest $\mathcal{M} = (M, \sigma_{\mathcal{B}})$ with $\sigma_{\mathcal{B}} = \mathsf{Sign}(\mathsf{sk}_{\mathcal{B}}, M)$ and payload
\begin{equation*}
    M = \bigl(\mathsf{rid},\, \mathsf{bid},\, \nu,\, \{(d_i, h_i, \tau_i)\}_{i=1}^n,\, \mathcal{R}\bigr),
\end{equation*}
binding round ID $\mathsf{rid}$, benchmark ID $\mathsf{bid}$, fresh nonce $\nu$, key digests $d_i = \mathsf{SHA256}(\mathsf{vk}_i)$, prompt digests $h_i = \mathsf{SHA256}(P_i)$, pass rules $\tau_i$, and registered participant keys $\mathcal{R}$. For each $\mathsf{pk}_{\mathcal{P}} \in \mathcal{R}$, solver and auditor derive the public attribution tag
\begin{equation}
\begin{aligned}
    \rho_{i,\mathcal{P}} &= H\bigl(\mathsf{rid},\, \mathsf{bid},\, i,\, h_i,\, \mathsf{pk}_{\mathcal{P}},\, \nu\bigr), \\
    H(z) &:= \bigl(\mathsf{SHA256}(\langle z \rangle) \bmod (p - 1)\bigr) + 1,
\end{aligned}
    \label{eq:ownership_binding}
\end{equation}
where $\langle z \rangle$ denotes canonical JSON serialization (parsed as an unsigned integer), mapping into $\mathbb{F}_p^* := \mathbb{F}_p \setminus \{0\}$ so that $\rho_{i,\mathcal{P}} \neq 0$. Under collision resistance of $H$, distinct keys or rounds yield distinct tags except with negligible probability; the circuit enforces $\rho_{i,\mathcal{P}} \cdot \rho_{\mathrm{nz}} = 1$ using a private inverse wire $\rho_{\mathrm{nz}} \in \mathbb{F}_p$, and the auditor recomputes $\hat{\rho}_{i,\mathcal{P}}$ via Eq.~\eqref{eq:ownership_binding} from $(M, \mathsf{pk}_{\mathcal{P}})$.

After the solver constructs $w_i$ and computes $\pi_i \gets \mathsf{Prove}(\mathsf{ek}_i; x_i, w_i)$ for $x_i = (s_i, \rho_{i,\mathcal{P}})$, participant $\mathcal{P}$ signs $\mathrm{msg}_i = (i, \mathsf{pk}_{\mathcal{P}}, d_i, s_i, \rho_{i,\mathcal{P}}, \pi_i)$ with $\sigma_{\mathcal{P}} = \mathsf{Sign}(\mathsf{sk}_{\mathcal{P}}, \mathrm{msg}_i)$ and publishes $\mathrm{env}_i = (\mathrm{msg}_i, \sigma_{\mathcal{P}})$. Public auditor $\mathcal{V}$ credits task $i$ to $\mathcal{P}$ iff $\mathsf{Audit}(\mathcal{M}, \mathsf{pk}_{\mathcal{P}}, \mathrm{env}_i) = 1$:
\textbf{(i)}~manifest signature $\mathsf{SigVer}(\mathsf{pk}_{\mathcal{B}}, M, \sigma_{\mathcal{B}}) = 1$, digests $(d_i, h_i)$, and $\mathsf{pk}_{\mathcal{P}} \in \mathcal{R}$;
\textbf{(ii)}~envelope signature $\mathsf{SigVer}(\mathsf{pk}_{\mathcal{P}}, \mathrm{msg}_i, \sigma_{\mathcal{P}}) = 1$ with matching $(i, \mathsf{pk}_{\mathcal{P}}, d_i)$;
\textbf{(iii)}~tag match $\rho_{i,\mathcal{P}} = \hat{\rho}_{i,\mathcal{P}} \neq 0$; and
\textbf{(iv)}~pass rule $s_i \models \tau_i$ and $\mathsf{Verify}(\mathsf{vk}_i; x_i, \pi_i) = 1$.
Over any published set $E$, each task counts at most once (retaining the best verified bound $s_i$ if multiple valid envelopes exist):
\begin{equation}
\begin{aligned}
    &\mathrm{Score}(\mathcal{P}; E) = \frac{1}{n}\,\Bigl|\bigl\{\, i \in [n] : \exists\,\mathrm{env}_i \in E, \\
    &\qquad\qquad\quad \mathsf{Audit}(\mathcal{M}, \mathsf{pk}_{\mathcal{P}}, \mathrm{env}_i) = 1 \,\bigr\}\Bigr|.
\end{aligned}
    \label{eq:score}
\end{equation}
Figure~\ref{fig:workflow} contrasts this flow with public and closed benchmarks; Algorithm~\ref{alg:zksnark_workflow} summarizes publishing and public auditing.

\begin{algorithm}[t]
\caption{Publishing and Four-Check Public Audit}
\label{alg:zksnark_workflow}
\begin{algorithmic}[1]
\small\raggedright
\REQUIRE Signed $\mathcal{M} = (M, \sigma_{\mathcal{B}})$ under $\mathsf{pk}_{\mathcal{B}}$, tasks $\{P_i\}$, keys $\{(\mathsf{ek}_i,\mathsf{vk}_i)\}$, $\mathsf{pk}_{\mathcal{P}} \in \mathcal{R}$.
\ENSURE $\mathrm{Score}(\mathcal{P}; E)$ and audited bounds.
\STATE \textbf{Harness:} select eligible responses $\{a_i\}$ by evaluation policy.
\FOR{each selected answer $a_i$}
    \STATE \textbf{Solver:} construct $(s_i, w_i)$ from $a_i$.
    \IF{$R_i(P_i, s_i, w_i) = 1$ \AND $s_i \models \tau_i$}
        \STATE Derive $\rho_{i,\mathcal{P}}$ via Eq.~\eqref{eq:ownership_binding}; set $x_i \gets (s_i, \rho_{i,\mathcal{P}})$.
        \STATE Compute $\pi_i \gets \mathsf{Prove}(\mathsf{ek}_i; x_i, w_i)$.
        \STATE \textbf{Participant $\mathcal{P}$:} sign $\mathrm{msg}_i = (i,\mathsf{pk}_{\mathcal{P}},d_i,s_i,\rho_{i,\mathcal{P}},\pi_i)$ and publish $\mathrm{env}_i = (\mathrm{msg}_i, \sigma_{\mathcal{P}})$; keep $a_i, w_i$ private.
    \ENDIF
\ENDFOR
\STATE \textbf{Auditor $\mathcal{V}$ (for $\mathsf{pk}_{\mathcal{P}}$ on $E$):} verify $\sigma_{\mathcal{B}}$, digests $(d_i, h_i)$, and $\mathsf{pk}_{\mathcal{P}} \in \mathcal{R}$ (else return $\bot$); set $S \gets \emptyset$ and best-bound map $B \gets \emptyset$.
\FOR{each envelope $\mathrm{env}_i = (\mathrm{msg}_i, \sigma_{\mathcal{P}}) \in E$}
    \STATE Recompute $\hat{\rho}_{i,\mathcal{P}}$ via Eq.~\eqref{eq:ownership_binding} from $(M, \mathsf{pk}_{\mathcal{P}})$; set $x_i \gets (s_i, \rho_{i,\mathcal{P}})$.
    \IF{$i \in [n]$, $\mathsf{SigVer}(\mathsf{pk}_{\mathcal{P}}, \mathrm{msg}_i, \sigma_{\mathcal{P}}) = 1$ with matching $(\mathsf{pk}_{\mathcal{P}}, d_i)$ \AND $\rho_{i,\mathcal{P}} = \hat{\rho}_{i,\mathcal{P}} \neq 0$ \AND $s_i \models \tau_i$ \AND $\mathsf{Verify}(\mathsf{vk}_i; x_i, \pi_i) = 1$}
        \STATE $S \gets S \cup \{i\}$; update $B[i]$ to the better of $B[i]$ and $s_i$.
    \ENDIF
\ENDFOR
\RETURN $\mathrm{Score}(\mathcal{P}; E) = |S|/n$ and $\{(i, B[i])\}_{i\in S}$.
\end{algorithmic}
\end{algorithm}

\subsection{Protocol Guarantees and Trust Boundaries}
\label{subsec:protocol_guarantees}

Assuming an authentic maintainer key, unforgeable signatures, and a sound Groth16 setup for the published circuits, \pbench{} provides three guarantees:

\paragraph{Validity and witness privacy.}
Completeness holds within each circuit's representation bounds and guard bands (Section~\ref{subsec:arithmetization}). Under standard Groth16 assumptions, knowledge soundness ensures a satisfying witness is extractable from any successful prover, and zero knowledge ensures $\pi_i$ reveals nothing beyond $(s_i, \rho_{i,\mathcal{P}})$. On bound-certifying tasks, solvers may prove either an attained objective value or any coarser passing threshold, balancing quantitative resolution against candidate-set size.

\paragraph{Attribution, not ownership.}
A valid signature authenticates endorsement by $\mathsf{pk}_{\mathcal{P}}$, and $\rho\cdot\rho_{\mathrm{nz}}=1$ couples $\rho_{i,\mathcal{P}}$ into the QAP: Groth16 weak simulation-extractability across distinct public inputs~\citep{baghery2021another} blocks mauling $\pi_i$ to another key or round, while signing $\mathrm{msg}_i$ prevents rerandomization on identical public inputs. Conversely, a cooperating solver can still generate a \emph{fresh} proof for $\mathcal{P}'$'s tag without $\mathcal{P}'$ holding the witness (tested live in 7 E2E cases, Appendix~\ref{app:repro}).

\paragraph{Harness trust boundaries.}
Equation~\eqref{eq:score} certifies mathematical credit over a published set $E$, not how $E$ was selected. Model identity, tool isolation, attempt count, and token budgets remain harness-reported conditions; in our centralized evaluation, the harness held per-model keys and logged an unsigned submission ledger for post-hoc cutoff replay (Appendix~\ref{app:eval_protocol}).

\begin{figure*}[t]
  \centering
  \includegraphics[width=0.95\textwidth]{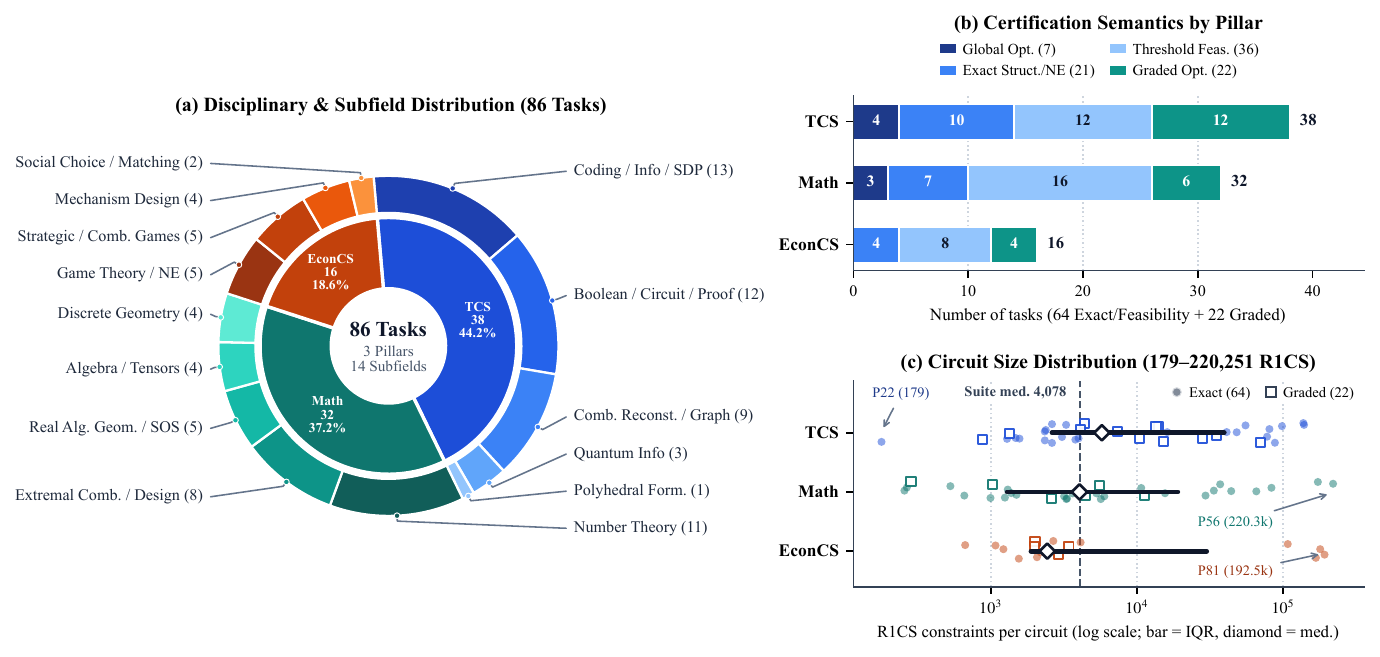}
  \caption{Overview of the 86-problem \pbench{} suite: \textbf{(a)}~three pillars and 14 subfields; \textbf{(b)}~certification semantics across Exact/Feasibility~(64: 29 verified-solvable + 35 open-frontier targets) and Graded Optimization~(22); \textbf{(c)}~R1CS constraint distribution across all 86 circuits (179--220,251; suite median 4,078; TCS / Math / EconCS medians 5,758 / 4,052 / 2,440).}
  \label{fig:benchmark_comp}
\end{figure*}

\subsection{Arithmetization and Groth16 Verification}
\label{subsec:circuit_encoding}

Each checker compiles over $\mathbb{F}_p$ into a Rank-1 Constraint System (R1CS) with $n_c$ constraints, $m{+}1$ variables, and matrices ${\mathbf{L}, \mathbf{R}, \mathbf{O} \in \mathbb{F}_p^{n_c \times (m+1)}}$:
\begin{equation}
    (\mathbf{L}\mathbf{z}) \circ (\mathbf{R}\mathbf{z}) = \mathbf{O}\mathbf{z},
    \label{eq:r1cs}
\end{equation}
where $\circ$ denotes the entrywise (Hadamard) product and $\mathbf{z} \in \mathbb{F}_p^{m+1}$ concatenates $1$, public inputs $x_i = (s_i,\rho_{i,\mathcal{P}})$, private witness variables, and auxiliary wires. Groth16~\citep{groth2016size} reduces Eq.~\eqref{eq:r1cs} to a Quadratic Arithmetic Program (QAP) checked by a single pairing equation over three group elements $\pi_i=(A,B,C)\in\mathbb{G}_1\times\mathbb{G}_2\times\mathbb{G}_1$ on BN254 pairing groups $\mathbb{G}_1, \mathbb{G}_2$ (Appendix~\ref{app:zkp_details}). Proof size is constant (three group elements) with constant-time pairing verification over two public inputs regardless of $n_c$. External SHA-256 tag derivation keeps all 86 circuits Poseidon-free (no in-circuit hashing) and purely algebraic. Our R1CS predicates and witness-free encoders are backend-agnostic: we choose Groth16 for tiny proofs and sub-second auditing past 200k constraints (trading off per-circuit Phase-2 setups audited via ceremony files, Appendix~\ref{app:repro}), whereas universal (PLONK; \citealp{gabizon2019plonk}) or transparent SNARKs (Halo, STARKs; \citealp{bowe2019recursive,bensasson2018scalable}) can instantiate the same circuits to avoid per-circuit ceremonies.

\section{The 86-Problem Mathematical Benchmark}
\label{sec:benchmark}

To test zero-knowledge evaluation beyond toy puzzles, we build a deterministic suite of 86 self-contained tasks (\texttt{P01}--\texttt{P86}) whose candidate constructions can be checked without a reference answer key. Each task ships publicly with its prompt, Circom circuit, frozen Groth16 verification key, signed pass rule, and witness-free JSON-to-Circom encoder (\texttt{src/encoders.py}).

\begin{table*}[t]
  \centering
  \small
  \setlength{\tabcolsep}{3.4pt}
  \begin{tabular}{rlcrrrrrrrr}
    \toprule
    \textbf{\#} & \textbf{Model} & \textbf{Eff.} & \textbf{Solv.\,(51,\%)} & \textbf{All\,(86)} & \textbf{Ex-S\,(29,\%)} & \textbf{Grad.\,(22,\%)} & \textbf{Math} & \textbf{TCS} & \textbf{Econ} & \textbf{Tok\,(86)} \\
    \midrule
    1 & \textbf{GPT-6-Astra}           & \texttt{high}  & \textbf{43 (84.3)} & \textbf{50.0\%} & \textbf{21 (72.4)} & \textbf{22 (100.0)} & \textbf{13} & \textbf{21} & \textbf{9} & 12,026 \\
    2 & \textbf{Gemini 4 Neon}$^\dagger$ & \texttt{xhigh} & 37 (72.5)          & 43.0\%          & \textbf{21 (72.4)} & 16 (72.7)           & 11          & 17          & \textbf{9} & 146,852 \\
    3 & \textbf{DeepSeek-V4.1-Flash}   & \texttt{high}  & 23 (45.1)          & 26.7\%          &  8 (27.6)          & 15 (68.2)           &  9          &  8          & 6          & 90,073 \\
    4 & \textbf{Inkling-2-Mini}$^\dagger$& \texttt{high}  & 13 (25.5)          & 15.1\%          &  4 (13.8)          &  9 (40.9)           &  4          &  6          & 3          & 106,065 \\
    5 & \textbf{Qwen3.8-27B}$^\dagger$   & \texttt{xhigh} &  9 (17.6)          & 10.5\%          &  2 (6.9)           &  7 (31.8)           &  2          &  3          & 4          & 117,881 \\
    6 & \textbf{GPT-6-Luna}            & \texttt{high}  &  4 (7.8)           &  4.7\%          &  0 (0.0)           &  4 (18.2)           &  1          &  2          & 1          & 3,508 \\
    7 & \textbf{Qwen3.5-9B}            & \texttt{think} &  1 (2.0)           &  1.2\%          &  0 (0.0)           &  1 (4.5)            &  0          &  1          & 0          & 71,632 \\
    \bottomrule
  \end{tabular}
  \caption{Proof-verified pass counts (and \%) at 128k across 86 tasks (Ed25519 + $\rho_{i,\mathcal{P}}$ + \texttt{snarkjs}), split into 51 verified-solvable (\texttt{P01}--\texttt{P50}, \texttt{P81}: 29 Exact-Solvable [Ex-S] + 22 Graded; Math 16/32, TCS 26/38, EconCS 9/16) and 35 open-frontier targets (0/35). Tok\,(86): mean first-attempt output tokens over all 86 tasks. $^\dagger$At 256k rescoring: Neon 46/51 (90.2\%; 53.5\% of 86), Inkling 14/51, Qwen3.8 10/51.}
  \label{tab:main_results}
\end{table*}

\subsection{Disciplinary Scope and Relation Modes}
\label{subsec:scope}

The 86 tasks span three pillars---Mathematics, EconCS (Game Theory), and Theoretical Computer Science (TCS)---and 14 subfields across Exact/Feasibility~(64) and Graded Optimization~(22) (Figure~\ref{fig:benchmark_comp}, Appendix~\ref{app:catalog}):

\paragraph{TCS (38 tasks, 5 subfields).}
Boolean approximation, sensitivity--degree, Reed--Muller nonlinearity, AND-gate and tensor rank, Nullstellensatz, tomography and turnpike reconstruction, SDP/codes/LABS, quantum/Bell nonlocality, and polyhedral formulations.

\paragraph{Mathematics (32 tasks, 5 subfields).}
SOS and Lyapunov certificates, elliptic curves, algebraic units, cubes/PTE/Euler bricks, Waring and sparse squares, SVP/Grassmannian/Heilbronn geometry, and girth-5, MOLS, Golomb, Costas, and Ramsey constructions.

\paragraph{EconCS (16 tasks, 4 subfields).}
Multi-player and bimatrix Nash equilibria, IC/IR lotteries, Bayesian persuasion, stable matchings, Condorcet domains, and CHSH, hat-guessing, and minimax switching games.

The 86 tasks form two tracks: (i)~51 verified-solvable tasks (\texttt{P01}--\texttt{P50}, \texttt{P81}; Math~16, TCS~26, EconCS~9), comprising 7 primal--dual/SOS \emph{global optimality} circuits (\texttt{P05, P07, P08, P11, P17, P19, P23}), 21 exact structural/equilibrium circuits, 1 minimax threshold circuit (\texttt{P81} $\le 47$), and 22 \emph{Graded Optimization} circuits (\texttt{P29}--\texttt{P50}); and (ii)~35 open-frontier targets (\texttt{P51}--\texttt{P80}, \texttt{P82}--\texttt{P86}; Math~16, TCS~12, EconCS~7) of unknown satisfiability (checked via relaxed fixtures, Appendix~\ref{app:boundary}).

\subsection{Arithmetization and Statement--Circuit Fidelity}
\label{subsec:arithmetization}

To avoid floating-point rounding in BN254 R1CS, our verifiers clear denominators into bounded integer arithmetic with bit-width guards against wrap-around modulo $p$. Across the suite, circuits check PSD Gram factorizations $G = L^\top D L$ ($D \ge 0$), LP slackness, and Nash best responses for optimality or equilibrium tasks; verify polynomial and tensor identities monomial-by-monomial; and enforce combinatorial constraints such as distinctness, girth-5/$C_4$ exclusion, Hamming distance, and tomography projections. Across all 86 tasks, circuit size spans 179 (\texttt{P22}) to 220,251 (\texttt{P56}) constraints (median 4,078; IQR $[1{,}996,\, 33{,}644]$), all sharing the \texttt{public [target, rho]} interface.

\begin{table*}[t]
  \centering
  \setlength{\tabcolsep}{4.2pt}
  \begin{tabular}{llccccccc}
    \toprule
    \textbf{ID} & \textbf{Objective (Dir.)} & \textbf{6-Astra} & \textbf{Neon} & \textbf{DS-4.1} & \textbf{Inkling} & \textbf{Q3.8} & \textbf{6-Luna} & \textbf{Q3.5} \\
    \midrule
    \texttt{P31} & Girth-5 ($n{=}22$) edges $|E|$ ($\uparrow$) & 45 & \textbf{47} & 44 & --- & --- & 44 & --- \\
    \texttt{P34} & Girth-5 ($n{=}28$) edges $|E|$ ($\uparrow$) & \textbf{66} & ---$^*$ & 63 & 62 & --- & --- & --- \\
    \texttt{P35} & $\text{MAJ}_3\circ\text{OR}_2$ $\ell_\infty$ err.\ ($\downarrow$, bp) & \textbf{4,099} & \textbf{4,099} & \textbf{4,099} & 5,000 & --- & 7,500 & --- \\
    \texttt{P36} & $\text{MAJ}_3(\text{OR}_3,\text{OR}_2^2)$ err.\ ($\downarrow$, bp) & \textbf{4,445} & \textbf{4,445} & 5,000 & 5,000 & --- & --- & 5,000 \\
    \texttt{P37} & Index coding $\mathbb{F}_2$-MinRank ($\downarrow$) & \textbf{4} & \textbf{4} & 7 & 7 & \textbf{4} & --- & --- \\
    \texttt{P38} & $9{\times}9$ nonnegative rank $\text{rank}_+$ ($\downarrow$) & \textbf{5} & \textbf{5} & --- & --- & ---$^\ddagger$ & --- & --- \\
    \texttt{P40} & $\mathbb{F}_{2^5}$ inversion AND gates ($\downarrow$) & \textbf{15} & ---$^*$ & --- & --- & --- & --- & --- \\
    \texttt{P41} & $\mathfrak{sl}_3(\mathbb{Q})$ Lie bracket rank ($\downarrow$) & \textbf{23} & ---$^*$ & --- & --- & --- & --- & --- \\
    \texttt{P43} & $x^{23}\in\mathbb{F}_{2^6}$ AND gates ($\downarrow$) & \textbf{16} & ---$^*$ & 24 & --- & --- & --- & --- \\
    \texttt{P44} & $3{\times}3$ Jordan tensor rank ($\downarrow$) & \textbf{14} & ---$^*$ & --- & 15 & 15 & 15 & --- \\
    \texttt{P49} & 2-Receiver persuasion ($\uparrow$, $\times 10^3$) & \textbf{8,777} & \textbf{8,777} & \textbf{8,777} & 8,444 & 8,444 & \textbf{8,777} & --- \\
    \texttt{P50} & 4-State persuasion ($\uparrow$, $\times 10^3$) & \textbf{9,649} & \textbf{9,649} & 7,884 & 7,419 & 7,447 & --- & --- \\
    \bottomrule
  \end{tabular}
  \caption{Verified Groth16 bounds ($\downarrow$ min., $\uparrow$ max.) on the 12 differing graded tasks (by ID/pillar; 10 tied omitted; ``---'' = fail/$>$128k; bp = $\times 10^4$; bold = best $\le$128k). $^*$At 256k, Neon beats 6-Astra on \texttt{P34}~(68), \texttt{P40}~(12), \texttt{P41}~(20), \texttt{P43}~(15), \texttt{P44}~(12) and ties on \texttt{P29}~(18,859); $^\ddagger$Q3.8 proves \texttt{P38}~(6).}
  \label{tab:graded_signals}
\end{table*}

\paragraph{Statement--circuit fidelity.}
Because Groth16 certifies compiled R1CS rather than prose statements, we audit soundness and completeness separately in Appendix~\ref{app:faithfulness}. For soundness, static scans confirm uniform public inputs, input range or Boolean guards across all 86 circuits, nonzero-denominator guards on all 60 rational circuits, and zero unconstrained hints across 25,662 assignments. Non-circular static interval arithmetic further proves zero BN254 wrap-around across 51 straight-line circuits (\texttt{P01}--\texttt{P50} plus \texttt{P68}, covering all 24 restricted circuits at $\le 226$ bits and \texttt{P01}--\texttt{P50} at $\le 244$ bits vs.\ 253-bit $p/2$), backed by 517 witness and mutation tests, a \texttt{P28} walkthrough, and 30 boundary checks on four archetype circuits (\texttt{P28, P11, P44, P81}). For completeness, 62 circuits match finite or bounded prompt domains, while 24 add bit-width caps, fixed-point guard bands on \texttt{P30} and \texttt{P33} ($>9.1\times$ and $>18.8\times$ margins), or four Boolean arities on \texttt{P68}. Exact enumeration rules out guard-band false rejections, the four-arity restriction preserves existence on \texttt{P68} (Appendix~\ref{app:soundness_fp}), and unbounded Python checkers confirm zero false negatives on our cohort (Section~\ref{subsec:main_results}).

\section{Experiments}
\label{sec:experiments}

We evaluate seven models across all 86 tasks for separation, budget sensitivity, and verification cost.

\subsection{Unified Evaluation Protocol}
\label{subsec:protocol}

\paragraph{Models and generation.}
We evaluate three proprietary models, GPT-6-Astra, GPT-6-Luna, and Gemini~4~Neon, and four open-weight models: DeepSeek-V4.1-Flash, Inkling-2-Mini, Qwen3.8-27B, and Qwen3.5-9B. Each runs at its high-effort reasoning setting (Table~\ref{tab:main_results}; full decoding details in Appendix~\ref{app:eval_protocol}) for a single zero-tool turn per prompt, without feedback or manual repair.

\paragraph{Selection and verification.}
The primary 128k leaderboard excludes truncated, unmetered, or over-budget outputs, and malformed JSON fails strictly. Eligible submissions must pass our four-check audit $\mathsf{Audit}(\mathcal{M}, \mathsf{pk}_{\mathcal{P}}, \mathrm{env}_i)=1$ against the manifest's signed integer-grid pass rules $\tau_i$ (Appendix~\ref{app:eval_protocol}). Across all 602 ledger cells, none have unknown status, and all 141 proofs, comprising 130 primary and 11 above-cutoff submissions, verify via \texttt{snarkjs}.

\subsection{Main Results}
\label{subsec:main_results}

\paragraph{Model separation by track.}
Separating the 51 verified-solvable tasks from the 35 open-frontier targets reveals wide model separation (Table~\ref{tab:main_results}). At 128k, solvable accuracy spans 2.0\% for Qwen3.5-9B to 84.3\% for GPT-6-Astra, with 44 of the 51 tasks distinguishing the cohort, while all models score 0/35 on the open-frontier track. Performance scales monotonically within both GPT and Qwen, and DeepSeek-V4.1-Flash leads open-weight models at 45.1\%, well ahead of Inkling-2-Mini and Qwen3.8-27B.

Difficulty also varies sharply across modes and domains. Most models score much lower on Exact tasks than on Graded optimization, as graded circuits credit any feasible construction beating a baseline whereas exact tasks leave no slack. The seven primal--dual or SOS global-optimality tasks are hardest (only the two leaders solve 4/7 each), since they require pairing a primal witness with a zero-gap dual certificate. Five solvable tasks resist all models even at 256k: dense SOS certificates (\texttt{P05, P07, P08}) and large cyclic turnpikes (\texttt{P20, P21}). For these five tasks, we release unscored reference proofs (Appendix~\ref{app:repro}). Together with the model proofs covering the other 46 tasks, they let anyone verify solvability across the entire track without seeing the answers. At 128k, both leaders saturate solvable EconCS~(9/9), leaving headroom in Math and TCS.

\paragraph{Representation audit and failure modes.}
Dropping all 24 circuits with representation restrictions leaves 62 unrestricted tasks on which the top three models keep the exact same ordering, with 23, 18, and 14 passes for 6-Astra, Neon, and DeepSeek. On those 24 restricted tasks, 56 of 168 cells pass and 48 truncate or exceed the budget; arbitrary-precision Python checkers audit all 64 remaining failures and confirm zero false negatives (Table~\ref{tab:diagnoses}, Appendix~\ref{app:boundary}). Nearly half of those failures are incomplete or malformed outputs concentrated in Luna and Qwen3.5-9B, while the rest fail mathematical conditions or pass thresholds. Within budget, neither 6-Astra nor Neon emits an invalid construction on these tasks, whereas DeepSeek usually finishes an output but misses a mathematical or threshold check.

\subsection{Comparing Hidden Constructions}
\label{subsec:graded}

\begin{figure*}[t]
  \centering
  \includegraphics[width=\textwidth]{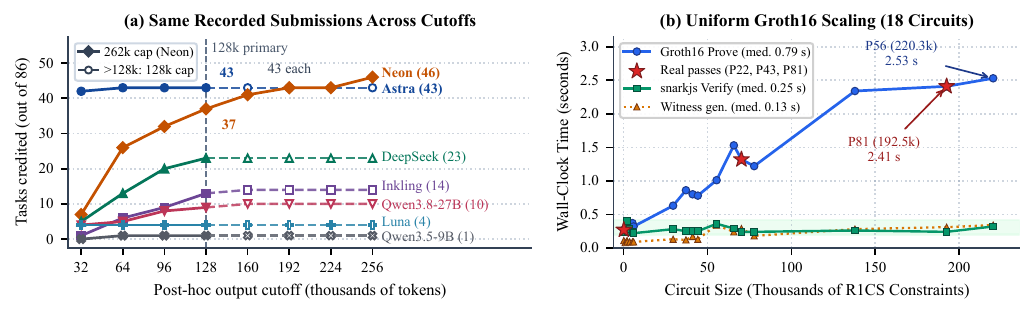}
  \caption{\textbf{(a)} Tasks credited at eight cutoffs on fixed outputs (dashed: 128k cap; solid: Neon, 262k). \textbf{(b)} Single-threaded times on 18 circuits (stars: \texttt{P22, P43, P81}); median witness/prove/verify times: 0.13/0.79/0.25\,s.}
  \label{fig:compute_zkp}
\end{figure*}

Graded circuits separate construction quality even when binary credit ties (Table~\ref{tab:graded_signals}). At 128k, 6-Astra passes all 22 graded tasks and improves over open-weight models across tensor rank, circuits, graphs, and persuasion---for example, lowering $3{\times}3$ Jordan rank from 15 to 14 on \texttt{P44} and cutting \texttt{P43} from 24 to 16 AND gates. Still, Neon leads \texttt{P31} at 128k (47 vs.\ 45 edges) and Qwen3.8 matches optimal MinRank~4 on \texttt{P37}. At 256k, Neon reaches 22/22 graded passes and beats 6-Astra on five of its six newly credited tasks (\texttt{P34, P40, P41, P43, P44}, tying on \texttt{P29}), finishing ahead on six objectives and tying on sixteen without exposing a single tensor factor, circuit, or graph edge.

Where an exact objective could narrow the feasible set to one solution, as on \texttt{P30}, \texttt{P47}, and \texttt{P48}, released proofs certify only the passing threshold, and we do the same on \texttt{P81} so multiple witnesses stay hidden.

\subsection{Sensitivity to the Scoring Budget}
\label{subsec:compute}

We rescore fixed outputs at eight cutoffs from 32k to 256k (Figure~\ref{fig:compute_zkp}(a)). At 128k, 6-Astra and Neon tie on solvable Exact tasks (21/29), so the six-task gap comes entirely from Graded tasks. Seven passes are exclusive to 6-Astra and one (\texttt{P14}) to Neon (exploratory two-sided sign test: $p = 9/128 \approx 0.070$, Figure~\ref{fig:heatmap}).

Neon passes all 37 solvable tasks it completes within 128k tokens. Ten more responses finish over budget and four are truncated. At 192k, the leaders tie at 43/86. At 256k, Neon gains credit for all seven tasks exclusive to 6-Astra at 128k, plus \texttt{P15} and \texttt{P22}. These nine additional passes (six Graded, three Exact) put Neon ahead under its wider native window (46/51 vs.\ 43/51; three discordant tasks, $p = 0.25$).

Inkling and Qwen3.8 each gain one pass (\texttt{P33}, \texttt{P38}) between 128,000 tokens and vLLM's $2^{17} = 131{,}072$ cap, beyond which their curves flatten by design. All 11 additional proofs verify under the same manifest. Across 86 tasks, 6-Astra averages 12,026 tokens versus Neon's 146,852 (Table~\ref{tab:main_results}). The ranking reversal thus reflects how scoring cutoffs interact with output length, not a new comparison under equal generation budgets. Across the five long-reasoning models, passing runs are shorter than failures, which often hit decoding caps: Qwen3.8 and Inkling truncate on 64 and 44 tasks, versus 24 for Neon, 12 for DeepSeek, and one for 6-Astra.

\subsection{Cryptographic Overhead}
\label{subsec:zkp_cost}

Model proofs span 719--727\,B (median 723\,B, each with a distinct $A \in \mathbb{G}_1$) and signed envelopes 1,081--1,094\,B (median 1,086\,B). On 18 circuits with 179--220,251 constraints (Figure~\ref{fig:compute_zkp}(b), Appendix~\ref{app:zkp_costs}), single-threaded WASM witness generation takes 0.08--0.34\,s (median 0.13\,s), Groth16 proving 0.25--2.53\,s (median 0.79\,s), and verification 0.22--0.40\,s (median 0.25\,s).

Proofs for different tasks can be generated and verified in parallel. Within each task, once the witness is available, the prover can also evaluate the R1CS rows in Eq.~\eqref{eq:r1cs} in parallel. In practice, our eight-core audit of 141 model proofs, 20 tamper probes, and six \texttt{P81} replay checks takes just 10.1\,s before ledger reconciliation, making independent verification practical at this scale.

\section{Discussion and Conclusion}
\label{sec:discussion}

\paragraph{Where proof-carrying evaluation fits.}
\pbench{} suits tasks with deterministic polynomial-time algebraic or combinatorial checkers---constructive mathematics, optimization certificates, and circuit or algorithm synthesis---complementing formal theorem proving such as zkPi~\citep{laufer2024zkpi} with sub-second verification of explicit objects. Keeping execution policy outside the circuit makes it composable with open harnesses, TEEs, or verifiable inference~\citep{sun2024zkllm,wang2026nanozk}.

\paragraph{Lessons for frontier benchmarking.}
Single-budget binary accuracy conceals construction quality and compute trade-offs; pairing graded bounds with a metered ledger separates concise reasoning from long-horizon search without re-running models. For developers, this also enables benchmarking unreleased internal models and establishing verifiable priority on the 35 open-frontier targets before disclosing constructions.

\paragraph{Conclusion.}
We introduced \pbench{}, a proof-carrying, witness-private evaluation framework and 86-problem benchmark across Math, TCS, and EconCS. Evaluating seven models shows that succinct, auditable Groth16 proofs separate accuracy and construction quality across budgets while keeping accepted solutions private. Future work could track progress on open optimization problems by certifying successively tighter bounds even when the optimum is unknown.

\newpage
\section*{Limitations}

\paragraph{Circuit expressiveness and setup.}
Groth16 certifies the compiled R1CS relation rather than free-form prose proofs or arbitrary-precision transcendentals, and proves global optimality only when an optimality certificate is encoded. Across our 86 tasks, 24 circuits add finite-domain caps, four-arity restriction (\texttt{P68}), or fixed-point guard bands (\texttt{P30}/\texttt{P33}), and six graded rules discretize strict inequalities onto a $10^{-4}$ grid (Section~\ref{subsec:arithmetization}, Appendix~\ref{app:boundary}). Groth16 also requires a trusted setup: our current prototype keys use a single-party Phase-2 setup (with independent key derivation checks for six leaderboard circuits and R1CS digest checks for all 86; verifying the remaining 80 keys requires external ceremony files), whereas a trustless production leaderboard requires a multi-party Phase-2 ceremony or a universal/transparent SNARK backend (Appendix~\ref{app:repro}).

\paragraph{Execution and disclosure scope.}
Public auditing verifies mathematical validity and signature attribution, not model weights, tool isolation, omitted attempts, or absence of third-party delegation; our centralized harness held per-model signing keys and logged an unsigned ledger. Zero knowledge prevents passive answer-key scraping and hides witnesses beyond the public statement, but publishing deterministic circuits cannot stop active offline solver search or RLVR training against the public verifiers, tight bounds can narrow the feasible set (mitigated via threshold-only proofs on \texttt{P30}/\texttt{P47}/\texttt{P48}), and we do not empirically measure contamination reduction.

\paragraph{Evaluation protocol.}
Each model was evaluated once per task, leaving sampling variance unmeasured. Backends differ in native output caps (128k on GPT APIs and vLLM, 262k on Neon) and provider tokenization, and post-hoc rescoring cannot recover outputs truncated during decoding.

\section*{Ethical Considerations}

\paragraph{Data provenance and privacy.}
All 86 tasks in \pbench{} are self-contained problems in mathematics, theoretical computer science, and economics \& computation formulated from standard mathematical definitions; the benchmark involves no human subjects, crowdworker annotation, personally identifiable information, or restricted datasets. Because accepted solutions and reasoning traces remain inside the solver's environment, the released archive contains only public prompts, deterministic circuits, verification keys, signed zero-knowledge proofs, and the metered submission ledger. None of the tasks pose dual-use safety or security hazards, and cryptographic proving and auditing add negligible compute overhead (seconds on CPU) compared with frontier LLM inference.

\paragraph{Responsible benchmarking and disclosure norms.}
A central risk of proof-carrying evaluation is over-claiming: because a valid Groth16 proof attests only to mathematical validity and key attribution, presenting it as proof of tool-free execution, single-attempt decoding, or unassisted model authorship would mislead stakeholders and enable undisclosed delegation. We mitigate this risk by stating trust boundaries explicitly, exposing native backend cap differences through multi-cutoff rescoring, and releasing witness-free audit scripts so third parties can independently inspect both proofs and scoring rules. Finally, while withholding witnesses curbs routine contamination, indefinitely concealing mathematical breakthroughs on open-frontier problems would run counter to open scientific progress; \pbench{} therefore treats witness privacy as an opt-in mechanism that supports verifiable scoring and priority claims without precluding later disclosure of full constructions.

\section*{Use of AI Assistants}

We used LLM-based coding agents to assist with software implementation, including drafting and refactoring Circom verifier circuits, witness encoders, evaluation and auditing scripts, and plotting utilities. All generated code was reviewed, tested, and verified through automated unit tests, R1CS constraint checks, and end-to-end cryptographic audits; the authors retain full responsibility for the final codebase and all released artifacts.

\bibliography{reference}

\appendix
\section{Groth16 Arithmetization Background}
\label{app:zkp_details}

This appendix details the algebraic reduction underlying Section~\ref{subsec:circuit_encoding}. An R1CS $(\mathbf{L}\mathbf{z})\circ(\mathbf{R}\mathbf{z})=\mathbf{O}\mathbf{z}$ with $n_c$ constraints and $m+1$ variables over $\mathbb{F}_p$ (254-bit prime $p > 2^{253}$) is interpolated over points $k\in\{1,\dots,n_c\}$ into degree-$(<\!n_c)$ polynomials $u_j(x), v_j(x), q_j(x) \in \mathbb{F}_p[x]$. Given assignment $\mathbf{z} = (z_0,\dots,z_m)^\top \in \mathbb{F}_p^{m+1}$ with $z_0 = 1$, define
\begin{equation}
\begin{aligned}
    U(x) &= \sum_{j=0}^{m} z_j u_j(x), \\
    V(x) &= \sum_{j=0}^{m} z_j v_j(x), \\
    W(x) &= \sum_{j=0}^{m} z_j q_j(x).
\end{aligned}
\end{equation}
All $n_c$ R1CS constraints hold if and only if $t(x)=\prod_{k=1}^{n_c}(x-k)$ divides $U(x)V(x)-W(x)$, i.e., $U(x)V(x)-W(x)=h(x)t(x)$ for some quotient polynomial $h(x)\in\mathbb{F}_p[x]$.

\begin{lemma}[Schwartz--Zippel]
Let $\mathbb{F}$ be a finite field and let $f(x)\in\mathbb{F}[x]$ be a nonzero univariate polynomial of degree at most $d \ge 0$. For $r$ sampled uniformly at random from $\mathbb{F}$, $\Pr[f(r)=0] \le d/|\mathbb{F}|$.
\end{lemma}
Since $\deg(U(x)V(x)-W(x)) \le 2(n_c-1)$, even for our largest circuit ($n_c=220{,}251$), $2(n_c-1)/p \approx 2^{-234.85} < 2^{-234}$. Full Groth16 knowledge soundness additionally relies on randomized proof elements, elliptic-curve pairing assumptions, and toxic-waste erasure during setup~\citep{groth2016size}. With verification-key points $\mathsf{IC}_0,\dots,\mathsf{IC}_\ell \in \mathbb{G}_1$ encoding public inputs $(x_1,\dots,x_\ell)=(s_i,\rho_{i,\mathcal{P}})$ ($\ell=2$), the verifier computes $\mathsf{vk}_x = \mathsf{IC}_0 + \sum_{j=1}^{\ell} x_j \mathsf{IC}_j$ and checks a single pairing equation over $\pi_i=(A,B,C)\in\mathbb{G}_1\times\mathbb{G}_2\times\mathbb{G}_1$ (where $G_1\in\mathbb{G}_1, G_2\in\mathbb{G}_2$ are group generators, $e:\mathbb{G}_1\times\mathbb{G}_2\to\mathbb{G}_T$ is the BN254 pairing, and $(\alpha,\beta,\gamma,\delta)$ are ceremony parameters encoded in $\mathsf{vk}_i$):
\begin{equation}
\begin{aligned}
    e(A,B) \stackrel{?}{=}\;& e(\alpha G_1, \beta G_2)\, e(\mathsf{vk}_x, \gamma G_2) \\
    &\cdot e(C, \delta G_2).
\end{aligned}
\end{equation}

\section{Complete 86-Problem Catalog}
\label{app:catalog}

Tables~\ref{tab:full_catalog_1}--\ref{tab:full_catalog_3} list all 86 tasks by discipline and subfield. The R1CS column gives the number of constraints required to verify a construction for each task.

\begin{table*}[!t]
  \centering
  \small
  \renewcommand{\arraystretch}{1.08}
  \setlength{\tabcolsep}{3.5pt}
  \begin{tabularx}{\textwidth}{@{}lllr>{\raggedright\arraybackslash}X@{}}
    \toprule
    \textbf{ID} & \textbf{Pillar} & \textbf{Subfield} & \textbf{R1CS} & \textbf{Problem Title (Exact)} \\
    \midrule
    P01 & Math & Algebra/Tensors & 530 & Ternary Quartic Exact 5-Term Waring Decomposition \\
    P02 & Math & Algebra/Tensors & 660 & Quaternary Cubic 5-Term Waring (Sylvester Apolarity) \\
    P03 & Math & Number Theory & 257 & Genus-1 Ternary Cubic $X^3+2Y^3-3Z^3=9XYZ$ Positive Point \\
    P04 & Math & Real Alg. Geom./SOS & 5,671 & Artin 17th Problem Rotated Motzkin SOS Certificate \\
    P05 & Math & Real Alg. Geom./SOS & 3,180 & Dense 35-Term Fractional-Min Quartic + SOS \\
    P06 & Math & Real Alg. Geom./SOS & 10,718 & Nonlinear 2D Cubic ODE Quartic Lyapunov + Dual SOS \\
    P07 & Math & Real Alg. Geom./SOS & 3,291 & 4-Variable Dense Homogeneous Quartic Sphere Minimization + Rational SOS \\
    P08 & Math & Real Alg. Geom./SOS & 3,331 & Dense Ternary Sextic (Degree-6) Sphere Minimization + Rational Cubic SOS \\
    P09 & Math & Algebra/Tensors & 1,309 & Quaternary Quartic Exact 7-Term Rational Waring Decomposition \\
    P10 & Math & Discrete Geometry & 267 & 12-Dimensional Scrambled Lattice Exact Unique Shortest Vector (SVP) \\
    P11 & TCS & Coding/Info/SDP & 1,575 & Weighted $C_5$ Lov\'asz $\theta$ Primal--Dual SDP \\
    P12 & TCS & Comb. Reconst./Graph & 2,345 & 7-Vertex 11-Edge Electrical Conductance Recovery \\
    P13 & TCS & Comb. Reconst./Graph & 2,347 & Cyclic Partial Digest / Turnpike on $\mathbb{Z}_{67}$ ($k{=}12$) \\
    P14 & TCS & Comb. Reconst./Graph & 3,076 & 2D Discrete Torus ($\mathbb{Z}_7\times\mathbb{Z}_{11}$) Partial Digest ($k{=}14$) \\
    P15 & TCS & Comb. Reconst./Graph & 2,627 & Cyclic Partial Digest / Turnpike on $\mathbb{Z}_{71}$ ($k{=}13$, A) \\
    P16 & TCS & Comb. Reconst./Graph & 2,627 & Cyclic Partial Digest / Turnpike on $\mathbb{Z}_{71}$ ($k{=}13$, B) \\
    P17 & TCS & Coding/Info/SDP & 3,992 & Weighted $C_7$ Lov\'asz $\theta$ Primal--Dual SDP \\
    P18 & TCS & Boolean/Circuit/Proof & 1,294 & Hilbert Nullstellensatz Refutation in $\mathbb{Q}[x,y,z]$ \\
    P19 & TCS & Coding/Info/SDP & 3,282 & 8-Vertex Asymmetric ($|\mathrm{Aut}|=1$) Goemans--Williamson Max-Cut Primal--Dual SDP \\
    P20 & TCS & Comb. Reconst./Graph & 5,834 & Cyclic Partial Digest / Turnpike Reconstruction on $\mathbb{Z}_{107}$ ($k{=}17$) \\
    P21 & TCS & Comb. Reconst./Graph & 4,051 & Cyclic Partial Digest / Turnpike Reconstruction on $\mathbb{Z}_{89}$ ($k{=}15$) \\
    P22 & TCS & Comb. Reconst./Graph & 179 & $11{\times}11$ Unique 4-Direction Exact Binary Discrete Tomography \\
    P23 & TCS & Coding/Info/SDP & 5,682 & 10-Vertex Asymmetric Rank-4 ($S^3$) Fractional Goemans--Williamson Max-Cut SDP \\
    P24 & TCS & Boolean/Circuit/Proof & 3,797 & 4-Variable Dense Scrambled Minimal-Degree-3 Hilbert Nullstellensatz Refutation \\
    P25 & EconCS & Game Theory/NE & 669 & 3-Player ($3{\times}3{\times}2$) Nonlinear Game Exact Rational NE \\
    P26 & EconCS & Game Theory/NE & 1,222 & $7{\times}7$ Asymmetric Bimatrix Game with Unique Hidden $4{\times}4$ Mixed NE \\
    P27 & EconCS & Game Theory/NE & 1,558 & $9{\times}9$ Asymmetric Bimatrix Game with Unique Hidden $5{\times}5$ Mixed NE \\
    P28 & EconCS & Game Theory/NE & 1,079 & Nonlinear 3-Player ($4{\times}4{\times}4$) Asymmetric Game Exact Rational NE \\
    \bottomrule
  \end{tabularx}
  \caption{Part~I of the \pbench{} catalog (\texttt{P01}--\texttt{P28}, Exact mode), comprising 7 primal--dual/SOS global-optimality tasks (\texttt{P05, P07, P08, P11, P17, P19, P23}) and 21 exact structural, identity, or equilibrium tasks.}
  \label{tab:full_catalog_1}
\end{table*}

\begin{table*}[!t]
  \centering
  \small
  \renewcommand{\arraystretch}{1.08}
  \setlength{\tabcolsep}{3.5pt}
  \begin{tabularx}{\textwidth}{@{}lllr>{\raggedright\arraybackslash}X@{}}
    \toprule
    \textbf{ID} & \textbf{Pillar} & \textbf{Subfield} & \textbf{R1CS} & \textbf{Problem Title (Graded)} \\
    \midrule
    P29 & Math & Discrete Geometry & 4,463 & Grassmannian Packing: 10 Rational Lines in $\mathbb{R}^4$ Minimizing Coherence \\
    P30 & Math & Number Theory & 1,025 & Cone-Separated Multiplicatively Independent Units in Totally Real Cubic Field $\mathbb{Q}(\alpha)$ \\
    P31 & Math & Extremal Comb./Design & 5,564 & Extremal Girth-5 ($\{C_3,C_4\}$-Free) Graph on $n{=}22$ Vertices \\
    P32 & Math & Discrete Geometry & 285 & 8-Dimensional Scrambled Lattice Shortest Vector Problem (SVP) \\
    P33 & Math & Number Theory & 2,621 & Cone-Separated Rank-3 Multiplicatively Independent Units in Totally Real Quartic Field $\mathbb{Q}(\alpha)$ \\
    P34 & Math & Extremal Comb./Design & 11,360 & Extremal Girth-5 ($\{C_3,C_4\}$-Free) Graph on $n{=}28$ Vertices \\
    P35 & TCS & Boolean/Circuit/Proof & 7,401 & $\mathrm{MAJ}_3\circ\mathrm{OR}_2$ ($n{=}6, d{=}3$) $\ell_\infty$ Boolean Poly Approx \\
    P36 & TCS & Boolean/Circuit/Proof & 14,161 & $\mathrm{MAJ}_3(\mathrm{OR}_3,\mathrm{OR}_2,\mathrm{OR}_2)$ ($n{=}7, d{=}3$) $\ell_\infty$ Poly Approx \\
    P37 & TCS & Coding/Info/SDP & 1,350 & Index Coding $\mathbb{F}_2$-MinRank on 12-Vertex Digraph \\
    P38 & TCS & Polyhedral Form. & 4,354 & $9{\times}9$ Exact Rational Nonnegative Rank $\mathrm{rank}_+(M)$ \\
    P39 & TCS & Quantum Info & 884 & $6{\times}6$ Quantum Bell Nonlocality on Rational $S^2$ \\
    P40 & TCS & Boolean/Circuit/Proof & 35,014 & $\mathbb{F}_{2^5}$ Inversion Multiplicative Complexity (AND Gates) \\
    P41 & TCS & Boolean/Circuit/Proof & 28,196 & $\mathfrak{sl}_3(\mathbb{Q})$ Lie Bracket Tensor Bilinear Rank \\
    P42 & TCS & Comb. Reconst./Graph & 4,105 & Fastest Mixing Markov Chain (FMMC) + Dual PSD \\
    P43 & TCS & Boolean/Circuit/Proof & 70,234 & Multiplicative Complexity (AND Gates) of $x\mapsto x^{23}$ in $\mathbb{F}_{2^6}$ \\
    P44 & TCS & Boolean/Circuit/Proof & 15,164 & Exact Bilinear Tensor Rank of $3{\times}3$ Symmetric Matrix Jordan Product $AB + BA$ \\
    P45 & TCS & Coding/Info/SDP & 10,368 & Nonlinear Binary Code $A(12, 5)$: Length 12, Min Hamming Distance 5 \\
    P46 & TCS & Quantum Info & 13,523 & Pure $[[12, k, 3]]$ Quantum Error-Correcting Stabilizer Code (Non-CSS) \\
    P47 & EconCS & Mechanism Design & 2,010 & 2-Item 6-Type Optimal IC/IR Lottery Mechanism \\
    P48 & EconCS & Mechanism Design & 3,432 & 3-Item 8-Type Multi-Lottery IC/IR Mechanism \\
    P49 & EconCS & Mechanism Design & 1,996 & Public Bayesian Persuasion with 2 Strategic Receivers (3 States, $2{\times}2$ Game) \\
    P50 & EconCS & Mechanism Design & 2,897 & 4-State, $3{\times}3$ Public Bayesian Persuasion with 2 Strategic Receivers \\
    \bottomrule
  \end{tabularx}
  \caption{Part~II of the \pbench{} catalog (\texttt{P29}--\texttt{P50}, Graded mode): all 22 Graded Optimization problems certifying witness feasibility and exposing achievable public objective bounds or active-slot counts checked against manifest-signed classical-baseline floors.}
  \label{tab:full_catalog_2}
\end{table*}

\begin{table*}[p]
  \centering
  \small
  \setlength{\tabcolsep}{3.5pt}
  \begin{tabularx}{\textwidth}{@{}lllr>{\raggedright\arraybackslash}X@{}}
    \toprule
    \textbf{ID} & \textbf{Pillar} & \textbf{Subfield} & \textbf{R1CS} & \textbf{Problem Title (Exact)} \\
    \midrule
    P51 & Math & Number Theory & 5,991 & Sum of Three Cubes: $x^3+y^3+z^3=114$ \\
    P52 & Math & Number Theory & 997 & $3{\times}3$ Magic Square of Distinct Integer Squares \\
    P53 & Math & Number Theory & 44,246 & Cubic Diophantine $z^2+y^2z+x^3=2$ (3 sols, $|x|>10^{50}$) \\
    P54 & Math & Number Theory & 3,640 & Rational Diophantine Septuple \\
    P55 & Math & Number Theory & 37,180 & Hall's Conjecture Extreme Pair ($x > 10^4 d^2$) \\
    P56 & Math & Algebra/Tensors & 220,251 & Sparse Square of a Dense Polynomial ($m^2 < n$) \\
    P57 & Math & Discrete Geometry & 29,521 & Heilbronn Triangle Problem ($n{=}15$ in Unit Square) \\
    P58 & Math & Extremal Comb./Design & 65,711 & Three Mutually Orthogonal Latin Squares of Order 10 \\
    P59 & Math & Extremal Comb./Design & 5,297 & $23{\times}23$ Maximal Determinant Sign Matrix \\
    P60 & Math & Number Theory & 1,251 & Ideal Prouhet--Tarry--Escott System of Size 11 (Degree 10) \\
    P61 & Math & Number Theory & 1,500 & Euler's Sum of Powers Conjecture Counterexample ($k{=}6$) \\
    P62 & Math & Number Theory & 1,383 & Perfect Euler Brick (Perfect Rational Cuboid) \\
    P63 & Math & Extremal Comb./Design & 15,598 & Costas Array of Order $n{=}32$ \\
    P64 & Math & Extremal Comb./Design & 83,418 & Golomb Ruler of Order 29 (Length $\le 622$) \\
    P65 & Math & Extremal Comb./Design & 173,335 & 4-Color Triangle-Free Ramsey Coloring of $K_{51}$ ($R(3,3,3,3)>51$) \\
    P66 & Math & Extremal Comb./Design & 33,644 & Extremal $C_4$-Free Graph $\mathrm{ex}(41; C_4) \ge 133$ \\
    P67 & TCS & Boolean/Circuit/Proof & 41,176 & $3{\times}3{\times}3$ Matrix Multiplication Bilinear Rank $\le 22$ over $\mathbb{Q}$ \\
    P68 & TCS & Boolean/Circuit/Proof & 137,878 & Boolean Sensitivity vs.\ Degree Separation ($s > d^{\log_3 6}$) \\
    P69 & TCS & Quantum Info & 55,431 & 6 Mutually Unbiased Bases (MUBs) in $\mathbb{C}^{12}$ \\
    P70 & TCS & Coding/Info/SDP & 77,833 & Binary Linear $[64, 11, \ge 27]$ Error-Correcting Code \\
    P71 & TCS & Coding/Info/SDP & 1,482 & Football Pool Ternary Covering Code $K_3(6,1) \le 72$ \\
    P72 & TCS & Boolean/Circuit/Proof & 88,090 & 11-Variable Boolean Function Nonlinearity $\ge 997$ ($\mathrm{RM}(1,11)$) \\
    P73 & TCS & Boolean/Circuit/Proof & 80,796 & $3{\times}3{\times}4$ Matrix Multiplication Bilinear Rank $\le 28$ over $\mathbb{Q}$ \\
    P74 & TCS & Coding/Info/SDP & 2,382 & Low Autocorrelation Binary Sequence (LABS) $N{=}67$ ($E \le 240$) \\
    P75 & TCS & Coding/Info/SDP & 16,149 & Snake-in-the-Box Induced Path in $Q_9$ (Length $\ge 192$) \\
    P76 & TCS & Coding/Info/SDP & 98,469 & Shannon Zero-Error Capacity of $C_7$: $\alpha(C_7^4) \ge 109$ \\
    P77 & TCS & Coding/Info/SDP & 139,385 & Constant-Weight Binary Code $A(17, 6, 6) \ge 114$ \\
    P78 & TCS & Coding/Info/SDP & 48,243 & Permutation Array $M(10, 9) \ge 50$ \\
    P79 & EconCS & Strategic/Comb. Games & 2,198 & 17-Symbol Classical CHSH Nonlocal Game ($\ge 67/289$) \\
    P80 & EconCS & Strategic/Comb. Games & 2,074 & 10-Player Ebert Hat-Guessing Game ($\le 119$ losses) \\
    P81 & EconCS & Strategic/Comb. Games & 192,523 & $13{\times}13$ Gale--Berlekamp Minimax Switching Game ($\le 47$) \\
    P82 & EconCS & Game Theory/NE & 179,803 & $6{\times}6$ Bimatrix Game with $\ge 76$ Regular Nash Equilibria \\
    P83 & EconCS & Social Choice/Matching & 168,004 & Knuth's Maximum Stable Matchings for $n{=}8$ ($\ge 269$) \\
    P84 & EconCS & Social Choice/Matching & 107,816 & Condorcet Domain on 8 Alternatives (Size $\ge 223$) \\
    P85 & EconCS & Strategic/Comb. Games & 2,682 & 19-Symbol Classical CHSH Nonlocal Game ($\ge 80/361$) \\
    P86 & EconCS & Strategic/Comb. Games & 4,124 & 11-Player Ebert Hat-Guessing Game ($\le 191$ losing states) \\
    \bottomrule
  \end{tabularx}
  \caption{Part~III of the \pbench{} catalog (\texttt{P51}--\texttt{P86}, Exact mode): 36 deterministic finite-field R1CS threshold-feasibility problems spanning Mathematics~(16), TCS~(12), and EconCS~(8), comprising 1 verified-solvable task (\texttt{P81}) and 35 open-frontier discovery targets (\texttt{P51}--\texttt{P80}, \texttt{P82}--\texttt{P86}) whose satisfiability is unknown.}
  \label{tab:full_catalog_3}
\end{table*}

\subsection{Representative Tasks and Graded Pass Rules}
\label{app:prompt_examples}

Each model receives one prompt per task and returns a single structured answer without external tools. The following examples illustrate how the scoring rule depends on the mathematical object requested.

\paragraph{Exact equilibrium (\texttt{P28}).}
Given three $4{\times}4{\times}4$ payoff tensors, find an exact Nash equilibrium. Each player reports four nonnegative integer weights with a positive sum. After normalization, every action played with positive probability must maximize that player's expected payoff (Appendix~\ref{app:walkthrough}).

\paragraph{Graded optimization (\texttt{P44}).}
Construct a rank-$r$ ($r \le 16$) bilinear decomposition over $\mathbb{Q}$ of the 6D $3{\times}3$ symmetric-matrix Jordan product $AB{+}BA$ with common denominator $1 \le \mathrm{den} \le 10^4$ and $r$ integer vector triples $(u_t, v_t, w_t) \in [-1000, 1000]^6$ satisfying $\sum_{t=0}^{r-1} u_{t,i} v_{t,j} w_{t,k} = \mathrm{den}\cdot T_{i,j,k}$ for all $i,j,k\in\{0,\dots,5\}$.

\paragraph{Open-frontier discovery (\texttt{P62}).}
Find seven positive integers $1 \le a < b < c \le 2^{60}{-}1$ and $1 \le d_{ab}, d_{ac}, d_{bc}, g \le 2^{61}{-}1$ satisfying $a^2{+}b^2=d_{ab}^2$, $a^2{+}c^2=d_{ac}^2$, $b^2{+}c^2=d_{bc}^2$, and $a^2{+}b^2{+}c^2=g^2$ (Perfect Euler Brick).

\paragraph{Calibration on existential open tasks.}
A relaxed bound lets us test a circuit even when no solution to the original problem is known. For example, on \texttt{P62} we can test whether a candidate satisfies $|a^2+b^2+c^2-g^2|\le s_i$ for a positive bound $s_i$. A scored proof requires $s_i=0$. Similarly, \texttt{P52} requires all eight line sums to agree, and \texttt{P58} requires three mutually orthogonal Latin squares. Relaxed bounds never earn credit. Table~\ref{tab:graded_rules} gives the separate pass rules for the 22 graded tasks.

\begin{table*}[p]
  \centering
  \small
  \setlength{\tabcolsep}{3.9pt}
  \begin{tabularx}{\textwidth}{@{}lrc>{\raggedright\arraybackslash}X@{\hspace{0.6em}}lrc>{\raggedright\arraybackslash}X@{}}
    \toprule
    \textbf{ID} & \textbf{Rule $\tau_i$} & \textbf{Sem.} & \textbf{Objective} & \textbf{ID} & \textbf{Rule $\tau_i$} & \textbf{Sem.} & \textbf{Objective} \\
    \cmidrule(r{3pt}){1-4}\cmidrule(l{3pt}){5-8}
    \texttt{P29} & $\le 22{,}000$ & $\downarrow$ & Grassmannian coherence ($\times 10^5$) & \texttt{P40} & $\le 24$ & count & $\mathbb{F}_{2^5}$ inversion AND gates \\
    \texttt{P30}$^\dagger$ & $\le 200$ & $\downarrow$ & Cubic unit coeff.\ $\max|c|$ & \texttt{P41} & $\le 29$ & count & $\mathfrak{sl}_3(\mathbb{Q})$ bilinear rank \\
    \texttt{P31} & $\ge 43$ & $\uparrow$ & Girth-5 ($n{=}22$) edges $|E|$ & \texttt{P42} & $\le 4{,}999$ & $\downarrow$ & FMMC $\mathrm{SLEM}$ ($\times 10^4$) \\
    \texttt{P32} & $\le 12$ & $\downarrow$ & 8D lattice SVP $\|v\|_2^2$ & \texttt{P43} & $\le 24$ & count & $x^{23}$ in $\mathbb{F}_{2^6}$ AND gates \\
    \texttt{P33} & $\le 250$ & $\downarrow$ & Quartic unit coeff.\ $\max|c|$ & \texttt{P44} & $\le 16$ & count & $3{\times}3$ Jordan tensor rank \\
    \texttt{P34} & $\ge 62$ & $\uparrow$ & Girth-5 ($n{=}28$) edges $|E|$ & \texttt{P45} & $\ge 28$ & $\uparrow$ & Nonlinear code $A(12,5)$ size \\
    \texttt{P35} & $\le 9{,}999$ & $\downarrow$ & $\mathrm{MAJ}_3\circ\mathrm{OR}_2$ $\ell_\infty$ ($\times 10^4$) & \texttt{P46} & $\ge 5$ & count & Pure $[[12,k,3]]$ QECC dim.\ $k$ \\
    \texttt{P36} & $\le 9{,}999$ & $\downarrow$ & $\mathrm{MAJ}_3(\mathrm{OR}_{3,2,2})$ $\ell_\infty$ ($\times 10^4$) & \texttt{P47}$^\dagger$ & $\ge 95{,}001$ & $\uparrow$ & 2-item IC/IR rev.\ ($\times 10^4$) \\
    \texttt{P37} & $\le 7$ & count & 12-vertex $\mathbb{F}_2$-MinRank & \texttt{P48}$^\dagger$ & $\ge 142{,}501$ & $\uparrow$ & 3-item IC/IR rev.\ ($\times 10^4$) \\
    \texttt{P38} & $\le 8$ & count & $9{\times}9$ nonnegative rank & \texttt{P49} & $\ge 7{,}500$ & $\uparrow$ & 3-state persuasion ($\times 10^3$) \\
    \texttt{P39} & $\ge 880{,}001$ & $\uparrow$ & 6$\times$6 Bell value ($\times 10^4$) & \texttt{P50} & $\ge 7{,}200$ & $\uparrow$ & 4-state persuasion ($\times 10^3$) \\
    \bottomrule
  \end{tabularx}
  \caption{Complete manifest-signed pass rules $\tau_i$ for all 22 Graded Optimization tasks (\texttt{P29}--\texttt{P50}). Sem.: $\downarrow$ upper bound, $\uparrow$ lower bound, count = active slots. $^\dagger$Released proofs on \texttt{P30, P47, P48} certify only the pass threshold to keep multiple feasible witnesses hidden (Section~\ref{subsec:graded}).}
  \label{tab:graded_rules}
\end{table*}

\section{Item-Level Results and Evaluation Protocol}
\label{app:pairwise}

\begin{figure*}[t]
  \centering
  \includegraphics[width=\textwidth]{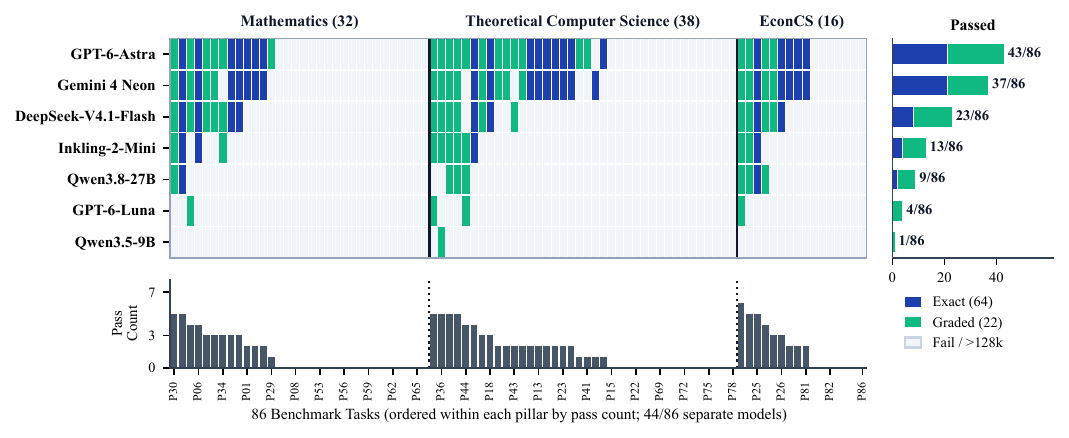}
  \caption{Verified passes at 128k by model and task. Blue and teal mark Exact and Graded passes, respectively. Unmarked cells include truncated and over-budget responses. Tasks are ordered by pass count within each discipline.}
  \label{fig:heatmap}
\end{figure*}

At 128k, 44 of 86 tasks distinguish models: at least one model passes and at least one fails to earn credit (Figure~\ref{fig:heatmap}). The two leading models share 36 passes. Seven further tasks are credited only to 6-Astra and one only to Neon in this pairwise comparison.

\subsection{Inference, Extraction, and Cutoff Protocol}
\label{app:eval_protocol}

\paragraph{Generation settings.}
GPT-6-Astra and GPT-6-Luna used high reasoning effort and a 128,000-token cap including reasoning tokens. Gemini~4 Neon used \emph{xhigh} effort and a 262,144-token cap. The four open-weight models had a cap of 128,000 tokens on \texttt{P60}--\texttt{P66}, \texttt{P71}--\texttt{P78}, and \texttt{P82}--\texttt{P86}, and 131,072 on the other tasks.

DeepSeek-V4.1-Flash (snapshot 1017) used high effort and default sampling. Eight requests that failed in transit were rerun without duplicate completions. Inkling-2-Mini (snapshot \texttt{b85c3cfa}, NVFP4/MXFP8) used high effort (0.9), temperature 1.0, and unrestricted sampling. Both Qwen models used reasoning mode with temperature 1.0, top-$p$ of 0.95 and top-$k$ of 20. Qwen3.8-27B used \emph{xhigh} effort.

\paragraph{Scoring.}
We score one response per task without repair or resampling after an incorrect answer. We extract the requested JSON object or array from the final response. A malformed answer earns no credit, even if its intended structure seems clear. The signed pass rule takes precedence over illustrative examples. For instance, \texttt{P40} allows up to 24 AND gates even though the prompt mentions a 20-gate construction. In contrast, \texttt{P41} requires at most 29 terms, strictly improving on the 30-term reference (Table~\ref{tab:graded_rules}).

\paragraph{Replaying the cutoff.}
At each cutoff from 32k to 256k in steps of 32k, we credit a verified proof only if the response finished within budget. Of 602 model--task pairs, 130 earned credit at 128k and 11 more at higher cutoffs. The signed proofs attest to correctness. The unsigned ledger records output lengths and termination status for all 602 pairs; these are reported by the harness, not certified by the proofs.

For Neon, all 46 credited responses completed in one attempt. Retries occurred only on truncated responses that received no credit. One such response (\texttt{P82}) exceeded the nominal cap by three tokens. Using the total session length instead of the first generation length yields identical scores at all eight cutoffs.

\subsection{Proof Cost Measurements}
\label{app:zkp_costs}

We timed 18 circuits on a single CPU thread on Apple Silicon (Figure~\ref{fig:compute_zkp}(b)). Compilation took 0.19--12.95\,s (median 0.815\,s) and is needed only once per circuit. We used accepted model constructions for \texttt{P22}, \texttt{P43}, and \texttt{P81}. For the other 15 tasks, we relaxed the target without changing the circuit. These measurements characterize the cost of proving and verifying a construction, not the cost of finding one or the attainability of the original target.

\section{Circuit Fidelity and Public Verification}
\label{app:faithfulness}

\subsection{From a Nash Equilibrium to Constraints}
\label{app:walkthrough}

Consider the three-player game in \texttt{P28} (Appendix~\ref{app:prompt_examples}). A mixed strategy is a best response if every action with positive probability attains the maximum expected payoff. The circuit checks this condition without normalizing the weights.

\paragraph{Strategy weights.}
Let $x,y,z$ be the three strategy vectors, each consisting of four nonnegative integer weights. Each weight is less than $2^{20}$. The circuit requires a multiplicative inverse for each sum of weights. Since each sum is less than $2^{22}$, requiring it to be nonzero in $\mathbb{F}_p$ ensures that it is positive as an integer. Normalizing each vector therefore yields a probability distribution.

\paragraph{Best responses.}
For player~1, define the unnormalized payoff for action $i$ as
\begin{equation*}
    q_i = \sum_{j,k} U_1[i,j,k]\,y_j z_k .
\end{equation*}
Dividing by $(\sum_j y_j)(\sum_k z_k)$ would scale every action's payoff by the same positive factor, preserving their order. Given a claimed maximum $v$, the circuit checks
\begin{equation*}
    \Delta_i = v-q_i \ge 0,\qquad x_i\Delta_i=0 .
\end{equation*}
The first condition rules out a better action; the second requires every action in the support to attain $v$. The same checks apply to the other two players. Since $|U_1[i,j,k]|\le 5$, we have $|q_i|<16\cdot 5\cdot 2^{40}<2^{47}$. A signed 48-bit payoff and an unsigned 48-bit slack suffice. The full circuit has 1,079 constraints.

\paragraph{What a passing proof certifies.}
For \texttt{P28}, any equilibrium suffices. For \texttt{P11}, both a feasible primal solution and a feasible dual solution with equal objective values are required to establish global optimality. For \texttt{P44}, a decomposition with 14 terms certifies rank at most 14, not that 14 is minimal. For \texttt{P81}, a construction attaining imbalance 45 can certify the weaker public bound of 47 without disclosing its attained value.

\subsection{Boundary Tests and Representation Limits}
\label{app:boundary}
\label{app:soundness_fp}

\begin{table*}[!tp]
  \centering
  \small
  \setlength{\tabcolsep}{4pt}
  \renewcommand{\arraystretch}{1.12}
  \begin{tabularx}{\textwidth}{@{}lcc>{\raggedright\arraybackslash}X>{\raggedright\arraybackslash}X@{}}
    \toprule
    \textbf{Task} & \textbf{Paired} & \textbf{Circuit only} & \textbf{Accepted example} & \textbf{Rejected example} \\
    \midrule
    \texttt{P28} & 7 & 1 & A different equilibrium & A strategy with zero total mass \\
    \texttt{P11} & 4 & 2 & Matching primal and dual optima & A feasible primal with an invalid dual \\
    \texttt{P44} & 6 & 2 & A 14-term decomposition & A 14-term solution reported as 13 \\
    \texttt{P81} & 7 & 1 & Imbalance 45 with a bound of 47 & The same matrix with a bound of 44 \\
    \bottomrule
  \end{tabularx}
  \caption{Boundary tests on four tasks. The independent mathematical checker and circuit agreed in all 24 paired tests. The six circuit-only tests altered internal values or public inputs that cannot be supplied as ordinary answers. All six were rejected.}
  \label{tab:boundary_tests}
\end{table*}

\paragraph{Agreement with the mathematical conditions.}
The 30 boundary tests in Table~\ref{tab:boundary_tests} include both alternative valid solutions and small changes that invalidate a certificate. For example, on \texttt{P44} both checks reject coordinates of $+1001$ or $-1001$, just outside the allowed range. These results and the 517 witness and perturbation tests across 86 tasks are archived observations. The latter used model answers for 44 tasks, reference constructions for seven, and relaxed targets for 35. A separate set of 12 synthetic boundary tests can be repeated without private answers.

\paragraph{Arithmetic bounds.}
For 62 tasks the circuit covers the stated domain. Of the other 24, 21 bound integers or denominators, two use fixed-point margins, and one restricts the number of Boolean inputs. We checked for both modular wrap-around and false rejections.

For the 51 straight-line circuits (\texttt{P01}--\texttt{P50} and \texttt{P68}), we propagated integer intervals from the declared input bounds through each arithmetic operation. Every intermediate value and equality difference lies strictly between $-p/2$ and $p/2$, so modular reduction cannot conceal a nonzero difference. The largest bounds require 244 bits overall and 226 bits among the 24 restricted tasks. This argument applies within the circuit domains; it does not establish that every solution admits such a representation.

\paragraph{False rejections.}
We rechecked the 64 in-budget failures on restricted tasks using arbitrary-precision arithmetic without the additional bounds. None satisfied the original conditions and pass rule: 29 were incomplete or malformed, 27 violated mathematical conditions, and eight missed the threshold (Table~\ref{tab:diagnoses}). These findings concern the observed responses, not all possible constructions. The public release includes the diagnoses but withholds raw responses to protect answers.

\begin{table}[htb]
\centering
\small
\setlength{\tabcolsep}{3.2pt}
\begin{tabular}{lrrrrr}
\toprule
\textbf{Restriction} & \textbf{Pass} & \textbf{Cut} & \textbf{Form} & \textbf{Math} & \textbf{Rule}\\
\midrule
Numeric caps (21) & 48 & 41 & 28 & 22 & 8\\
Fixed-point (2) & 8 & 3 & 0 & 3 & 0\\
Arity subset (1) & 0 & 4 & 1 & 2 & 0\\
\midrule
\textbf{Total (24)} & \textbf{56} & \textbf{48} & \textbf{29} & \textbf{27} & \textbf{8}\\
\bottomrule
\end{tabular}
\caption{Primary outcomes across the 24 tasks with additional representation restrictions (168 cells). Cut: $>128\text{k}$ or truncated; among remaining failures, Form = missing/malformed construction, Math = failed original mathematical condition, Rule = missed pass threshold.}
\label{tab:diagnoses}
\end{table}

\paragraph{Why four input sizes suffice for \texttt{P68}.}
We seek a Boolean function of degree $d>1$ whose sensitivity at the origin exceeds $d^{\log_3 6}$ on at most 16 variables. Since $6^{\log_3 6}>16$, only $d=2,3,4,5$ are possible. The smallest admissible sensitivities are $4,7,10,14$, respectively. Retain that many sensitive coordinates and fix all others to zero. Sensitivity at the origin now equals the number of retained inputs, and degree cannot increase or fall below two, since an affine Boolean function has sensitivity at most one. Conversely, a function on any of these four input sizes with full sensitivity at the origin and degree at most the corresponding $d$ satisfies the original inequality. The restriction therefore preserves existence, though not every truth table.

\paragraph{Rounding margins for \texttt{P30} and \texttt{P33}.}
For a polynomial $u$ with coefficients bounded by $B$, replacing a real root $r$ with its approximation $\hat r$ incurs error at most $B\sum_{k=1}^{\deg u}|r^k-\hat r^k|$. At the respective pass bounds of 200 and 250, the maximum errors are below $1.10\times10^{-4}$ and $2.66\times10^{-4}$, well within the margins of $10^{-3}$ and $5\times10^{-3}$. To check that these margins exclude no valid solutions, we enumerated both coefficient boxes using exact integer arithmetic and root intervals of width $10^{-24}$. The respective numbers of admissible units per cone were $(2,1)$ and $(2,2,2)$. The log-embedding matrix restricted to expanding coordinates is strictly diagonally dominant, so choosing one unit from each cone gives a multiplicatively independent tuple. Both feasible tuples for \texttt{P30} and all eight for \texttt{P33} passed at their exact maximum coefficient and failed when the bound was tightened by one.

Publishing an exact objective on \texttt{P30}, \texttt{P47}, or \texttt{P48} can identify a unique solution, so we certify only the passing threshold. For \texttt{P33}, all eight solutions differ only in sign and have maximum absolute coefficient 102. Reporting 250 instead would not enlarge the feasible set.

\subsection{What Can Be Verified Independently}
\label{app:repro}

\paragraph{Proofs and scores.}
Anyone can verify all 141 signed model proofs and recompute scores at each cutoff using the reported lengths and termination status. Seven end-to-end tests illustrate the distinction between endorsement and authorship. Re-signing an existing proof under a different key fails, but a cooperating solver can generate a fresh proof for another participant's tag. The signature identifies the endorsing key, not the solver.

\paragraph{Verification keys.}
Recompiling all 86 circuits reproduces the published constraint-system digests. For six leaderboard circuits (\texttt{P11, P22, P28, P30, P37, P49}), the released setup material also permits independent verification that the keys derive from these constraints. These six circuits cover 23 of the 141 model proofs. For the remaining 80, checking key derivation requires additional setup material. No such check establishes erasure of the setup secrets.

\paragraph{Reference proofs.}
The model proofs cover 46 distinct tasks across all cutoffs. For the remaining five verified-solvable tasks (\texttt{P05, P07, P08, P20, P21}), we provide separate reference proofs under the same prompts, constraints, and pass rules. All five include the material needed to verify their key derivation. The reference round uses separate signing keys and independent single-party Phase-2 setups. It does not validate the leaderboard keys. We exclude reference proofs from model scores and timing results.

\end{document}